\documentclass[journal]{IEEEtran}
\usepackage{cite}
\usepackage{amsmath,amssymb,amsfonts}
\usepackage{amsthm}
\usepackage{graphicx}
\usepackage{booktabs}
\usepackage{array}
\usepackage[hidelinks]{hyperref}

\newtheorem{theorem}{Theorem}
\newtheorem{lemma}{Lemma}
\newtheorem{proposition}{Proposition}
\newtheorem{priorthm}{Theorem}

\theoremstyle{definition}
\newtheorem{definition}{Definition}
\newtheorem{example}{Example}

\newcommand{\E}{\mathcal{E}}
\newcommand{\R}{\mathbb{R}}
\newcommand{\tr}{^{\top}}
\newcommand{\Uk}{\mathcal{U}_k}
\newcommand{\Wk}{\mathcal{W}_k}
\newcommand{\PTDF}{T}

\begin{document}

\title{N-1-1 Bounding Sets Beyond Branches in Linear Network Models: Injection Elements, Adjustment, and Corrective Redispatch}

\author{Timothy~N.~Thacker%
\thanks{T.~N.~Thacker is with the Min H. Kao Department of Electrical Engineering and Computer Science, The University of Tennessee, Knoxville, TN 37996 USA, and with CURENT (e-mail: tthacke3@vols.utk.edu).}}

\markboth{}{Thacker: N-1-1 Bounding Sets Beyond Branches in Linear Network Models}

\maketitle

\begin{abstract}
This paper closes three gaps in prior work computing minimum bounding sets of N-1-1 branch-outage pairs for thermal and voltage limits in linear network models: injection elements, adjustment between contingencies, and corrective redispatch with emergency ratings. Generators, HVDC poles and load losses enter as injection changes whose interaction with a branch outage is bounded by a cut-space cosine with a budget independent of network size. Under adjustment, the most violated constraint is found by a single-outage search in the post-contingency network. Each first contingency is returned with a witness: the few post-contingency constraints that force its redispatch or prove none exists. A count of active constraints explains why witnesses have at most 12 constraints while Helly's theorem allows more than 250. The TPL-001-5.1 category P6 sequence is posed as a two-stage linear program solved by row and column generation. On four public systems of up to 2{,}869 buses, the mixed search matches brute force on every criterion checked, with 156 to 4{,}271 times fewer evaluations, and the bound-based separation matches enumeration wherever checked. On IEEE 118 and ACTIVSg200, emergency ratings with the second action reduce insecure first contingencies by 35 to 51\% at an emergency factor of 1.2.
\end{abstract}

\begin{IEEEkeywords}
Contingency analysis, N-1-1, generator outages, redispatch, security-constrained optimal power flow, transmission planning.
\end{IEEEkeywords}

%======================================================================
\section*{Nomenclature}
%======================================================================

\noindent\emph{Sets and indices}
\begin{IEEEdescription}[\IEEEsetlabelwidth{$H,\,H_{-O}$}]
\item[$\E$] Contingency elements.
\item[$k$, $j$] First and second contingency.
\item[$m$, $\sigma$] Monitored branch and flow direction, $\sigma=\pm1$.
\item[$g$, $b$] Generator (or other injection) and branch.
\item[$O$] Set of elements that are out.
\end{IEEEdescription}

\noindent\emph{Network}
\begin{IEEEdescription}[\IEEEsetlabelwidth{$H,\,H_{-O}$}]
\item[$A$, $W$, $L$] Incidence matrix, $\mathrm{diag}(b_\ell)$ of the branch susceptances, and Laplacian $A\tr WA$.
\item[$f$, $R$] Branch flows and ratings.
\item[$T$, $d_{mj}$] PTDF matrix, and LODF of branch $m$ for outage $j$.
\item[$\Pi$, $Q$] Projector $W^{1/2}AL^+A\tr W^{1/2}$ onto the cut space, and $Q=I-\Pi$ onto the cycle space.
\item[$\xi_m$] Exposure of a monitored branch, $\sqrt{b_mQ_{mm}}$.
\item[$S_b$] Outage stress, $f_b/\sqrt{b_bQ_{bb}}$.
\item[$c_{mb}$] Cycle-space cosine, $Q_{mb}/\sqrt{Q_{mm}Q_{bb}}$.
\end{IEEEdescription}

\noindent\emph{Outage model}
\begin{IEEEdescription}[\IEEEsetlabelwidth{$H,\,H_{-O}$}]
\item[$H$, $H_{-O}$] System matrix, before and after outage $O$.
\item[$U_o\Sigma_oU_o\tr$] Term that element $o$ removes from $H$.
\item[$z_o$, $r_o$] Released state and injection change of $o$.
\item[$K_O$] Outage matrix $\Sigma_O^{-1}-U_O\tr H^{-1}U_O$.
\item[$D_o$, $\Omega_o$] Scaling and signs, $D_oK_{oo}D_o=\Omega_o$.
\item[$C$, $c$] Normalized outage matrix of a pair, $D_OK_OD_O$, and norm of its off-diagonal block.
\item[$\gamma_o$] Exposure $D_oU_o\tr H^{-1}\ell$ of a quantity $\ell\tr\Delta z$.
\item[$\bar s_o$, $\rho_{o|p}$] Stress of $o$ after its own injection change, and stress added to $o$ by the injection change of $p$.
\item[$\tau_{gb}$, $E_g$] Cut-space cosine and injection energy.
\end{IEEEdescription}

\noindent\emph{Adjustment and redispatch}
\begin{IEEEdescription}[\IEEEsetlabelwidth{$H,\,H_{-O}$}]
\item[$u$, $\Uk$] Adjustment after $k$ and its feasible set.
\item[$q$] Cost vector of an adjustment.
\item[$\Wk$] Witness of first contingency $k$.
\item[$F$, $\delta$] Variables strictly inside their bounds, and degeneracy of a vertex.
\item[$R^N$, $R^E$] Normal and emergency ratings, $R^E=\kappa R^N$.
\item[$v_j$, $\zeta_j$] Second-stage redispatch and load loss after $j$.
\item[$\omega$, $\mu$] Weight of the second stage and penalty on load loss.
\end{IEEEdescription}

%======================================================================
\section{Introduction}
%======================================================================

\IEEEPARstart{T}{he} prior work \cite{thacker2026} computes, for linear network models, the smallest set of N-1-1 branch-outage pairs that reproduces the worst value of every violated thermal and voltage criterion. DC flows are bounded by a cycle-space cosine, and a coupling norm is used for models in which an outage subtracts a semi-definite low-rank term from a symmetric positive definite matrix. Using these bounds, a best-first search reproduced brute force on five public systems. That work has three limitations:
\begin{enumerate}
\item \emph{Branches only.} Definition~2 of \cite{thacker2026} covers elements that remove a matrix term. NERC TPL-001-5.1 category P6 also lists shunt devices and DC poles, and category P3 lists generators \cite{nerc_tpl001}. Generators and DC poles change an injection.
\item \emph{Enumerated adjustment.} The Python implementation enumerated every constraint of the redispatch program at each iteration. Theorem~6(ii) of \cite{thacker2026} proves that few constraints fix the optimal value, not the optimal adjustment, and its Helly bound ($d=53$ and 152 on IEEE 118) does not explain the 4 to 8 constraints that were observed.
\item \emph{One rating, one action.} The program of \cite{thacker2026} uses one rating for elements and one corrective action. In practice, and as permitted by \cite{nerc_tpl001}, transmission planners may use emergency ratings of elements and post-contingency load shedding to maintain compliance.
\end{enumerate}

\subsection{Related Work}

The screening of double outages with guarantees in the DC model was introduced by Turitsyn and Kaplunovich. They express the pair response as the sum of the two single responses plus an interference term, and filter candidate pairs using bounds derived from distribution factors without missing a violating pair \cite{turitsyn2012,kaplunovich2016}. Reference \cite{kaplunovich2013} extends the filter to generator pairs, where the lost output is picked up by the remaining units in proportion to output times a droop coefficient. Those filters return a list containing every violating pair as demonstrated on the Polish system. The goal here is the smallest set of pairs that includes a worst case of every violated criterion, with adjustment and corrective action included. Pairs of a generator and a branch, category P3 contingencies, are treated alongside branch pairs and generator pairs.

Generalized distribution factors extend outage sensitivities to multiple-line outages \cite{guler2007}, while the impact of line outages on flows has been examined through dual network theory and collective effects \cite{ronellenfitsch2017,kaiser2020,guo2020}. N-1-1 has been posed as an interdiction problem inside optimal power flow \cite{fan2012} and relieved with corrective switching \cite{abdikhorsand2017}.

Corrective security-constrained dispatch, where post-contingency actions relieve constraints, dates back to \cite{monticelli1987}, and \cite{capitanescu2011} surveys it. Limits on the state reached just after a contingency, before any corrective action, were added in \cite{capitanescu2007}. Optimization has identified constraints that can be removed from such programs without changing the feasible set \cite{ardakani2013}, and two-stage programs of this type are commonly solved by column-and-constraint generation \cite{zeng2013}. Commercial planning tools offer a related function: PowerGEM's TARA includes a security-constrained redispatch (SCRD) that minimizes the amount of redispatched power in preventive or corrective mode \cite{tara}. None of these computes a minimum bounding set of pairs, though Turitsyn and Kaplunovich's work aligns most closely.

\subsection{Approach and Contributions}

One observation addresses the first two gaps of \cite{thacker2026}. Split the model into a network part, which is linear and changes by low-rank terms under an outage, and an injection part, which is local to a bus. In DC the injection part is constant, and under adjustment it is affine in the controls. Thus, the outage algebra of \cite{thacker2026} carries over unchanged. The third gap is a modeling problem: the sequence becomes a two-stage program whose second stages are created only when needed. The contributions are:
\begin{enumerate}
\item An interaction bound for pairs that include an injection element (Theorem~\ref{thm:inter}) and a cut-space budget for generator--branch coupling that does not grow with network size (Theorem~\ref{thm:budget}). Together they extend the exact best-first search of \cite{thacker2026} to mixed pairs of branches and generators (Section~\ref{sec:elements}).
\item An exact solution of the adjustment problem in which the most violated constraint is found by a single-outage search. Every first contingency gets a witness, whose size is known from the vertex, and the chosen adjustment is verified against every other constraint (Section~\ref{sec:adjust}).
\item An exact solution of the complete P6 sequence, with emergency and normal ratings, a corrective action between the outages, a second corrective action and load loss. Second stages that are never violated are proved unnecessary and never formed (Section~\ref{sec:scopf}).
\end{enumerate}
The tools behind these results are standard and are not claimed as new: the Woodbury identity, proportional pickup by participation factors, the counting of active constraints at a vertex, and row and column generation. Lemma~\ref{lem:shift} and Lemma~\ref{lem:gg} apply them. Lemma~\ref{lem:gg} with pickup in proportion to output is the pair formula of \cite{kaplunovich2013} with equal droop coefficients. Section~\ref{sec:cases} compares the mixed search with brute force, the adjustment with full enumeration, and the corrective program with a fully written-out program on IEEE 30, 39 and 57.

%======================================================================
\section{Results Used From Prior Work}\label{sec:prior}
%======================================================================

The results of \cite{thacker2026} used below are restated as Theorems~A--D so that this work is self-contained. A \emph{criterion} is a monitored branch with a direction, $(m,\sigma)$. Its value for a pair is $\sigma f_m$ after the pair, and it is violated when that exceeds $R_m$. A set of pairs \emph{bounds} the criteria when it contains a pair that attains the worst value of every violated criterion, and a \emph{minimum bounding set} is a smallest such set. Voltage criteria have the same form.

A low-rank outage model has a system matrix $H\succ0$ from which element $o$ removes $U_o\Sigma_oU_o\tr$. The DC model is an example: $H$ is the Laplacian with the reference bus removed, $U_o$ is the incidence column of the branch, $\Sigma_o=b_o$, and $z_o$ is the angle across it.

\begin{priorthm}[Pair formula {\cite[Th.~4]{thacker2026}}]\label{thm:prior-pair}
If $K_O$ is nonsingular then $H_{-O}$ is nonsingular, and the branch outages alone give $\Delta z^O=H^{-1}U_OK_O^{-1}z_O$. The inertia of $K_O$ decides whether the outage collapses the model.
\end{priorthm}

\begin{priorthm}[Interaction {\cite[Th.~5]{thacker2026}}]\label{thm:prior-inter}
Scale each element so that its diagonal block of $C=D_OK_OD_O$ is $\Omega_o$, which is symmetric and orthogonal, and equal to $I$ in DC. If the off-diagonal block of $C$ has norm $c<1$, then $\|C^{-1}\|\le1/(1-c)$ and
\begin{equation}\label{eq:priorinter}
|\gamma\tr(C^{-1}-\Omega)s|\le\frac{c}{1-c}\,\|\gamma\|\,\|s\| .
\end{equation}
In DC, $c=|c_{kj}|$, $C$ is the Gram matrix of two unit vectors $w_k$, $w_j$ of the cycle space, and the change of flow on $m$ is $-\sqrt{b_m}\langle Q_{:m},\,Yx\rangle$ with $Y=[w_k\;w_j]$ and $x=C^{-1}s$.
\end{priorthm}

\begin{priorthm}[Exact search {\cite[Th.~3]{thacker2026}}]\label{thm:prior-search}
A search that evaluates pairs in decreasing order of any valid upper bound, and stops when the next bound is at most the larger of $R_m$ and the best value found, returns the worst value of the criterion.
\end{priorthm}

\begin{priorthm}[Helly bound {\cite[Th.~6]{thacker2026}}]\label{thm:prior-helly}
Let $d$ be the dimension of $\Uk$. If no adjustment satisfies every constraint, some $d+1$ constraints are already infeasible over $\Uk$. Otherwise some $d$ constraints give the same optimal value.
\end{priorthm}

%======================================================================
\section{Elements That Are Not Branches}\label{sec:elements}
%======================================================================

\subsection{A Generalized Low-Rank Outage Model}

\begin{definition}\label{def:gen}
Element $o$ is described by a branch term $U_o\Sigma_oU_o\tr$ of rank $\nu_o\ge0$ with $\Sigma_o$ nonsingular, a vector $z_o\in\R^{\nu_o}$, and an injection change $r_o\in\R^n$. After outage set $O$, with $r_O=\sum_{o\in O}r_o$,
\begin{equation}\label{eq:gen}
H_{-O}\,\Delta z^O=U_O\Sigma_Oz_O+r_O,\qquad H_{-O}=H-U_O\Sigma_OU_O\tr .
\end{equation}
\end{definition}

A branch has $r_o=0$. A pure injection element (generator, HVDC pole, load loss) has $\nu_o=0$. Table~\ref{tab:catalog} lists the elements of categories P3 and P6.

\begin{lemma}[Shift, then remove]\label{lem:shift}
Let $x^r=H^{-1}r_O$. If $K_O$ is nonsingular,
\begin{equation}\label{eq:shift}
\Delta z^O=x^r+H^{-1}U_OK_O^{-1}\bigl(z_O+U_O\tr x^r\bigr).
\end{equation}
The collapse test of Theorem~\ref{thm:prior-pair} is unchanged.
\end{lemma}
\begin{proof}
Write $U$, $\Sigma$, $K$ and $z$ for $U_O$, $\Sigma_O$, $K_O$ and $z_O$.
\begin{enumerate}
\item By the Woodbury identity,
\begin{equation*}
H_{-O}^{-1}=H^{-1}+H^{-1}UK^{-1}U\tr H^{-1}.
\end{equation*}
\item Applied to $U\Sigma z$, and using $U\tr H^{-1}U=\Sigma^{-1}-K$,
\begin{align*}
H_{-O}^{-1}U\Sigma z&=H^{-1}U\bigl[I+K^{-1}(\Sigma^{-1}-K)\bigr]\Sigma z\\
&=H^{-1}UK^{-1}z .
\end{align*}
\item Applied to $r_O$, it gives $x^r+H^{-1}UK^{-1}U\tr x^r$.
\end{enumerate}
The sum of the last two is \eqref{eq:shift}. The matrix $H_{-O}$ does not contain $r_O$, so the collapse test does not change.
\end{proof}

The physical reading is to apply the injection change first, then remove the branches from the shifted state. In DC, the flows after a generator $g$ and a branch $b$ follow from single-outage data,
\begin{equation}\label{eq:gbflow}
f^{gb}_m=f_m+\Delta f^g_m+d_{mb}\,(f_b+\Delta f^g_b),
\end{equation}
at a constant cost per monitored branch.

\begin{table}[t]
\caption{Contingency Elements in the Generalized Model}\label{tab:catalog}
\centering
\footnotesize
\begin{tabular}{@{}p{0.34\columnwidth}p{0.6\columnwidth}@{}}
\toprule
Element & Branch term and injection change\\
\midrule
Circuit, transformer, phase shifter & one term in DC, $r=0$\\
Multi-branch (common tower, breaker failure) & stacked terms, $r=0$\\
Shunt capacitor or reactor & bus-local term in the voltage model, none in DC\\
Series compensation bypass & indefinite $\Sigma$, $c<1$ checked\\
Generator & $r_g=P_g(\alpha^{(g)}-e_g)$, pickup by the participation factors $\alpha^{(g)}$\\
HVDC pole & $r=P_{\rm pole}(e_{\rm inv}-e_{\rm rect})$; filter banks as shunt terms\\
Load loss or interruption & $r$ only\\
\bottomrule
\end{tabular}
\end{table}

\subsection{Interaction of a Mixed Pair}

For a pair $O=\{k,j\}$ let $\Delta^k$, $\Delta^j$ and $\Delta^{kj}$ be the changes of a monitored quantity $\ell\tr\Delta z$ and $\Delta^\times=\Delta^{kj}-\Delta^k-\Delta^j$ their \emph{interaction}. The injection change of an element acts in two ways: it changes the stress of the element itself, and it changes the stress of the other element. Define
\begin{equation}\label{eq:stress}
\bar s_o=D_o(z_o+U_o\tr H^{-1}r_o),\qquad \rho_{o|p}=D_oU_o\tr H^{-1}r_p ,
\end{equation}
and collect $\bar s=(\bar s_k,\bar s_j)$, $\rho^\times=(\rho_{k|j},\rho_{j|k})$ and $\gamma=(\gamma_k,\gamma_j)$.

\begin{theorem}[Interaction]\label{thm:inter}
The interaction is
\begin{equation}\label{eq:inter}
\Delta^\times=\gamma\tr(C^{-1}-\Omega)\,\bar s+\gamma\tr C^{-1}\rho^\times .
\end{equation}
If $c<1$, then
\begin{equation}\label{eq:interbound}
|\Delta^\times|\le\frac{\|\gamma\|\,\bigl(c\,\|\bar s\|+\|\rho^\times\|\bigr)}{1-c},
\end{equation}
and in DC, for the flow on $m$,
\begin{equation}\label{eq:interdc}
|\Delta^\times_m|\le\frac{\xi_m\bigl(|c_{kj}|\,\|\bar s\|+\|\rho^\times\|\bigr)}{\sqrt{1-|c_{kj}|}} .
\end{equation}
\end{theorem}
\begin{proof}
\emph{Formula.} In Lemma~\ref{lem:shift}, $K_O^{-1}=D_OC^{-1}D_O$ and $D_O(z_O+U_O\tr x^r)=\bar s+\rho^\times$, because $r_O=r_k+r_j$. Hence
\begin{equation*}
\Delta^{kj}=\ell\tr H^{-1}(r_k+r_j)+\gamma\tr C^{-1}(\bar s+\rho^\times).
\end{equation*}
For one element, $\Delta^o=\ell\tr H^{-1}r_o+\gamma_o\tr\Omega_o\bar s_o$. Subtracting the two single changes leaves \eqref{eq:inter}.

\emph{General bound.} Theorem~\ref{thm:prior-inter} bounds the first term of \eqref{eq:inter}, and $\|C^{-1}\|\le1/(1-c)$ bounds the second.

\emph{DC bound.} By Theorem~\ref{thm:prior-inter}, $\Delta^\times_m=-\sqrt{b_m}\langle Q_{:m},Yy\rangle$ with $y=(C^{-1}-I)\bar s+C^{-1}\rho^\times$. Because $\|Yy\|^2=y\tr Cy$ and $C$ has eigenvalues $1\pm c$,
\begin{align*}
\|Y(C^{-1}-I)\bar s\|^2&=\bar s\tr(C^{-1}-2I+C)\,\bar s\le\frac{c^2}{1-|c|}\,\|\bar s\|^2,\\
\|YC^{-1}\rho^\times\|^2&=\rho^{\times\top}C^{-1}\rho^\times\le\frac{\|\rho^\times\|^2}{1-|c|}.
\end{align*}
The Cauchy--Schwarz inequality with $\sqrt{b_m}\,\|Q_{:m}\|=\xi_m$ gives \eqref{eq:interdc}.
\end{proof}

\emph{Generator and branch.} If $k=g$ is a pure injection element, it has no block in $C$, so $C=\Omega_b$ and the interaction is $\gamma_b\tr\Omega_b\rho_{b|g}$. In DC this is
\begin{equation}\label{eq:gbinter}
\Delta^\times_m=-\xi_m\,c_{mb}\,\rho_{b|g},\qquad \rho_{b|g}=\frac{\Delta f^g_b}{\sqrt{b_bQ_{bb}}} .
\end{equation}

\subsection{The Cut-Space Budget}

The single-outage change of flow due to $r_g$, scaled by the branches, is $y_g=W^{1/2}AL^+r_g$, that is, $(y_g)_b=\Delta f^g_b/\sqrt{b_b}$. It lies in the cut space, so $\Pi y_g=y_g$. Let $E_g=\|y_g\|=(r_g\tr L^+r_g)^{1/2}$ be the injection energy and define the cut-space cosine
\begin{equation}\label{eq:tau}
\tau_{gb}=\frac{\langle\Pi e_b,y_g\rangle}{\|\Pi e_b\|\,\|y_g\|}=\frac{(y_g)_b}{\sqrt{\Pi_{bb}}\,E_g} .
\end{equation}
Then $\rho_{b|g}=\tau_{gb}E_g\sqrt{\Pi_{bb}/Q_{bb}}$. Branch--branch coupling lives in the cycle space and injection--branch coupling in the cut space.

\begin{theorem}[Cut-space budget]\label{thm:budget}
For every injection element with $r_g\ne0$,
\begin{equation}\label{eq:budget}
\sum_b\Pi_{bb}\,\tau_{gb}^2=1 .
\end{equation}
Hence fewer than $1/(\varepsilon^2\eta)$ branches with $\Pi_{bb}\ge\eta$ have $|\tau_{gb}|>\varepsilon$, a count that does not depend on network size.
\end{theorem}
\begin{proof}
By \eqref{eq:tau}, $\Pi_{bb}\tau_{gb}^2=(y_g)_b^2/E_g^2$. Summing over $b$ gives $\|y_g\|^2/E_g^2=1$. Each branch counted contributes more than $\varepsilon^2\eta$ to a sum equal to one.
\end{proof}

This is the dual of Theorem~2 of \cite{thacker2026}. By \eqref{eq:gbinter}, if $|\tau_{gb}|\le\varepsilon$ then
\begin{equation}\label{eq:weak}
|\Delta^\times_m|\le\varepsilon\,\xi_m\,E_g\,\beta_{mb},\qquad \beta_{mb}=|c_{mb}|\sqrt{\Pi_{bb}/Q_{bb}} .
\end{equation}
The inequality of arithmetic and geometric means splits the product, so that for every $t>0$ the scores
\begin{equation}\label{eq:scores}
w_g=\sigma\Delta^g_m+\frac{\varepsilon\xi_m}{2t}E_g^2,\qquad w_b=\sigma\Delta^b_m+\frac{\varepsilon\xi_mt}{2}\beta_{mb}^2
\end{equation}
satisfy $\sigma\Delta^{gb}_m\le w_g+w_b$. Generator--branch pairs with $|\tau_{gb}|>\varepsilon$ are evaluated with \eqref{eq:gbflow}.

\subsection{Generator Pairs}

Let $\alpha$ be the participation factors of the units in service. When the units in $O$ are lost, the remaining units pick up the lost power proportionally, $\alpha^{(O)}=(\alpha-\sum_{g\in O}\alpha_ge_g)/(1-\sum_{g\in O}\alpha_g)$, and $r_O=\sum_{g\in O}P_g(\alpha^{(O)}-e_g)$.

\begin{lemma}[Generator pairs]\label{lem:gg}
With $\PTDF$ the PTDF matrix, the interaction of units 1 and 2 is
\begin{equation}\label{eq:gg}
\Delta^\times=\PTDF\,\frac{P_1\alpha_2(\alpha^{(1)}-e_2)+P_2\alpha_1(\alpha^{(2)}-e_1)}{1-\alpha_1-\alpha_2} .
\end{equation}
\end{lemma}
\begin{proof}
\begin{enumerate}
\item From the definition, $(1-\alpha_1-\alpha_2)\,\alpha^{(12)}=(1-\alpha_1)\,\alpha^{(1)}-\alpha_2e_2$. Subtracting $(1-\alpha_1-\alpha_2)\,\alpha^{(1)}$ from both sides,
\begin{equation*}
\alpha^{(12)}-\alpha^{(1)}=\frac{\alpha_2(\alpha^{(1)}-e_2)}{1-\alpha_1-\alpha_2},
\end{equation*}
and the same with 1 and 2 exchanged.
\item In $r_{12}-r_1-r_2$ the terms in $e_1$ and $e_2$ cancel, which leaves $P_1(\alpha^{(12)}-\alpha^{(1)})+P_2(\alpha^{(12)}-\alpha^{(2)})$.\qedhere
\end{enumerate}
\end{proof}

With $\alpha$ proportional to output, $P_1\alpha_2=P_2\alpha_1$ and \eqref{eq:gg} is the formula of \cite{kaplunovich2013} with equal droop coefficients. The interaction is small when the participation factors are. Let $M_m$ be the largest magnitude of the PTDF of a generator bus on $m$, so that $|\PTDF_m(\alpha^{(O)}-e_g)|\le2M_m$. For $\alpha_{\max}<\frac12$ the interaction on $m$ is at most
\begin{equation*}
\frac{2M_m\,(P_1\alpha_2+P_2\alpha_1)}{1-2\alpha_{\max}},
\end{equation*}
which again splits into a term for each unit. The mixed search runs the best-first search over three streams, branch--branch, generator--branch and generator--generator, merged by bound. Theorem~\ref{thm:prior-search} applies because it only needs valid bounds.

%======================================================================
\section{Adjustment Between Contingencies}\label{sec:adjust}
%======================================================================

\subsection{Problem}

After first contingency $k$ the operator chooses an adjustment $u$ in the polyhedron $\Uk$ given by ramp limits, unit limits and power balance. A \emph{constraint} is a triple $(m,\sigma,j)$ that requires $\sigma f^{k,u,j}_m\le R_m$ after second contingency $j$, where $j$ may also stand for no second contingency, and one $u$ must satisfy all of them:
\begin{equation}\label{eq:adj}
\min_{u\in\Uk}\ q\tr u\quad\text{s.t.}\quad \sigma f^{k,u,j}_m\le R_m\quad\forall\,(m,\sigma,j).
\end{equation}
An adjustment is an injection change, so Lemma~\ref{lem:shift} applies and every constraint is linear in $u$. On IEEE 118 there are about 65{,}000 constraints per first contingency.

\subsection{What a Witness Is}

In computer science, a \emph{witness} is a small piece of evidence returned with an answer, from which the answer can be checked without repeating the computation \cite{mcconnell2011}. A two-coloring is a witness that a graph is bipartite, and an odd cycle is a witness that it is not. In linear programming, the constraints carrying the dual solution are a witness of the optimal value, and an infeasible subset of the constraints \cite{chinneck2008} is a witness of infeasibility.

Here the answer is the status of a first contingency, and the evidence is a short list of constraints: the post-contingency overloads that the adjustment has to prevent.

\begin{definition}[Witness]\label{def:witness}
A set $\Wk$ of constraints is a \emph{witness} of first contingency $k$ if
\begin{enumerate}
\item $k$ is secured by an adjustment, and \eqref{eq:adj} with only the constraints in $\Wk$ has the same optimal value; or
\item $k$ is insecure, and no $u\in\Uk$ satisfies the constraints in $\Wk$.
\end{enumerate}
\end{definition}

\begin{example}
Two units exchange $u$ with $0\le u\le1$ at a cost $u$. Two outages require $u\ge0.5$ and $u\ge0.3$, and a third allows $u\le0.8$. The cheapest adjustment is $u=0.5$ and the witness is the one constraint $u\ge0.5$. If the third outage allows only $u\le0.4$, no adjustment works and the witness is the pair $u\ge0.5$, $u\le0.4$.
\end{example}

For the planner, the witness of a secured $k$ explains why redispatch is required and to what extent, whereas the witness of an insecure $k$ lists the overloads that cannot be relieved simultaneously. In either case, the list identifies the second contingencies worth studying after $k$. The witness does not show that a specific adjustment is acceptable. When the reduced program has several optima, one of them may violate a constraint that was left out, and Theorem~6(ii) of \cite{thacker2026} proves only the value. Thus, the result for a secured $k$ is a witness \emph{and} a verification, which is the proof by the bounds below that the chosen $u^*$ satisfies every other constraint. With $J(\Wk)$ the second contingencies in the witness, the adjusted bounding set is $\bigcup_k\{k\}\times J(\Wk)$.

\subsection{Finding the Most Violated Constraint}

For fixed $k$, the network without $k$ is a DC network with projector $Q^{(k)}=Q-Q_{:k}Q_{k:}/Q_{kk}$, and each second contingency is a single outage in it,
\begin{equation}\label{eq:postk}
f^{k,u,j}_m=f^{k,u}_m-\xi^{(k)}_m\,c^{(k)}_{mj}\,S^{(k)}_j(u),
\end{equation}
where $\xi^{(k)}$, $c^{(k)}$ and $S^{(k)}$ are computed from $Q^{(k)}$ and the flows $f^{k,u}$.

\begin{proposition}[Immunity after $k$]\label{prop:immune}
At a given $u$, branch $m$ cannot be overloaded by any second contingency if
\begin{equation*}
|f^{k,u}_m|+\xi^{(k)}_m\max_j|S^{(k)}_j(u)|\le R_m .
\end{equation*}
For any other criterion $(m,\sigma)$, visit $j$ in decreasing order of $|S^{(k)}_j(u)|$ and stop when $\sigma f^{k,u}_m+\xi^{(k)}_m|S^{(k)}_j(u)|\le\max(R_m,\hat v)$, with $\hat v$ the largest value found. If a constraint of $(m,\sigma)$ is violated, $\hat v$ is the largest value.
\end{proposition}
\begin{proof}
A cosine satisfies $|c^{(k)}_{mj}|\le1$, so by \eqref{eq:postk} the value for $j$ is at most $\sigma f^{k,u}_m+\xi^{(k)}_m|S^{(k)}_j(u)|$. The first claim is the case where this bound never exceeds $R_m$. For the second, the bounds are visited in decreasing order, and Theorem~\ref{thm:prior-search} applies.
\end{proof}

\begin{proposition}[Constraints that cannot bind]\label{prop:robust}
Let $\bar c_k$ be the cost of any feasible adjustment and $\mathcal L_k=\{u\in\Uk:q\tr u\le\bar c_k\}$. A constraint that holds for every $u\in\mathcal L_k$ can be removed from \eqref{eq:adj} without changing its optimal value or its optimal set.
\end{proposition}
\begin{proof}
Removing constraints cannot raise the optimal value, so every optimum of the reduced program costs at most $\bar c_k$ and lies in $\mathcal L_k$. It therefore satisfies the removed constraints and is feasible for \eqref{eq:adj}, where no point costs less. The two programs have the same value and the same optima.
\end{proof}

With cost $\|u\|_1$ and power balance $\sum_iu_i=0$, the test of Proposition~\ref{prop:robust} is closed form. The positive and negative parts of $u$ each sum to at most $\bar c_k/2$, so for a constraint $a\tr u\le\beta$,
\begin{equation*}
\max_{u\in\mathcal L_k}a\tr u\le\tfrac12\,\bar c_k\,\bigl(\max_ia_i-\min_ia_i\bigr).
\end{equation*}

\subsection{How Large a Witness Can Be}

Problem \eqref{eq:adj} is a linear program in $n$ bounded variables (the increases and decreases of the units, and any load interruption) with one balance equation. An optimal vertex has at least $n$ active constraints. Let $F$ be the set of variables strictly inside their bounds at the vertex, and let the \emph{degeneracy} $\delta\ge0$ be the number of active constraints, including bounds and the balance equation, in excess of $n$.

\begin{theorem}[Size of a witness]\label{thm:basis}
If $k$ is secured by an adjustment, the constraints of \eqref{eq:adj} that are active at an optimal vertex form a witness with
\begin{equation}\label{eq:count}
|\Wk|=|F|-1+\delta .
\end{equation}
If $k$ is insecure, the constraints active at an optimal vertex of
\begin{equation}\label{eq:phase1}
\min_{u\in\Uk,\;t}\ t\quad\text{s.t.}\quad\sigma f^{k,u,j}_m\le R_m+t
\end{equation}
form a witness with $|\Wk|=|F|+\delta$. The constraints with a nonzero dual variable already form a witness in both cases.
\end{theorem}
\begin{proof}
\emph{The constraints with nonzero duals are a witness.} Keep only those constraints, with the same duals on them, on the bounds and on the balance equation. The vertex stays feasible, the duals stay feasible, and complementary slackness still holds. By linear programming duality the optimal value does not change. In \eqref{eq:phase1} the optimal value is $t^*>0$ when $k$ is insecure, so the constraints that are kept cannot be satisfied with $t=0$.

\emph{The count.} Constraints with nonzero duals are active, so the active constraints contain a witness and form one themselves. Of the $n+\delta$ active constraints, one is the balance equation and $n-|F|$ are bounds. The remaining $|F|-1+\delta$ are constraints of \eqref{eq:adj}. Problem \eqref{eq:phase1} has one more variable, $t$, which is unbounded, and its vertex has $n+1+\delta$ active constraints. The same subtraction leaves $|F|+\delta$.
\end{proof}

The count is known once the program is solved. It is small because, under ramp limits, most units end at a bound and few are in $F$. The Helly bound of Theorem~\ref{thm:prior-helly} depends on the number of units and not on the vertex.

%======================================================================
\section{Corrective Redispatch for the P6 Sequence}\label{sec:scopf}
%======================================================================

Section~\ref{sec:adjust} finds an adjustment that secures a first contingency under one rating. In practice, emergency ratings are often used in contingency analysis, and planning engineers find corrective actions with tools such as the SCRD of PowerGEM's TARA \cite{tara}. This section states the complete N-1-1 sequence as an optimization, following the corrective formulations of \cite{monticelli1987,capitanescu2007}, and solves it in DC.

\subsection{Problem}

The sequence consists of four states: immediately after $k$, after the adjustment $u$, immediately after $j$, and following a second corrective action. The emergency rating applies immediately after an outage, while the normal rating applies after each action.

For first contingency $k$, the flows and the sensitivities to injections are $f^k_m=f^0_m+d_{mk}f^0_k$ and $\PTDF^k_{m:}=\PTDF_{m:}+d_{mk}\PTDF_{k:}$. After a second contingency $j$,
\begin{align*}
f^{kj}_m&=f^k_m+d^{(k)}_{mj}f^k_j,\qquad \PTDF^{kj}_{m:}=\PTDF^k_{m:}+d^{(k)}_{mj}\PTDF^k_{j:},\\
d^{(k)}_{mj}&=\frac{d_{mj}+d_{mk}d_{kj}}{1-d_{kj}d_{jk}} .
\end{align*}
Subscripts $g$ and $L$ select generator and load columns. The ratings are $R^N$ and $R^E=\kappa R^N$ with $\kappa\ge1$. The first-stage control $u$ lies in the ramp box with $\mathbf 1\tr u=0$ and $p_g+u$ within unit limits. For each $j$, the second stage is a redispatch $v_j$, with $p_g+u+v_j$ within unit limits and $|v_j|\le r_2p^{\max}$, and a load loss $0\le\zeta_j\le p_d$, with $\mathbf 1\tr v_j+\mathbf 1\tr\zeta_j=0$. The program is
\begin{align}
\min\ &q\tr|u|+\omega\textstyle\sum_j\bigl(q\tr|v_j|+\mu\mathbf 1\tr\zeta_j\bigr)\label{eq:scopf}\\
\text{(I)}\ &\sigma f^k_m\le R^E_m,\nonumber\\
\text{(II)}\ &\sigma(f^k_m+\PTDF^k_{m,g}u)\le R^N_m,\nonumber\\
\text{(III)}\ &\sigma(f^{kj}_m+\PTDF^{kj}_{m,g}u)\le R^E_m\quad\forall j,\nonumber\\
\text{(IV)}\ &\sigma\bigl(f^{kj}_m+\PTDF^{kj}_{m,g}(u+v_j)+\PTDF^{kj}_{m,L}\zeta_j\bigr)\le R^N_m\quad\forall j,\nonumber
\end{align}
for every $m$ and $\sigma$, with $q,\mu,\omega\ge0$. Constraint (I) has no control: if it fails, $k$ is an N-1 violation and no corrective action applies. Constraint (III) decides whether $u$ survives the second outage, and (IV) is where the second action and load loss are applied. The weight $\omega$ sets the second stage against the first. As $\omega\to0$ the first-stage cost is minimized before the load loss, and $\omega=1/|\E|$ gives the expected cost under uniform second contingencies.

\begin{proposition}[Reductions and monotonicity]\label{prop:mono}
(i) With $\kappa=1$ and no second stage, \eqref{eq:scopf} is \eqref{eq:adj} with cost $q\tr|u|$, together with (I). (ii) With $\kappa=1$, the second stages are zero at some optimum. (iii) The optimal cost does not increase with $\kappa$, and a first contingency that is secure for some $\kappa$ is secure for every larger $\kappa$.
\end{proposition}
\begin{proof}
(i) holds by inspection. (ii) When $R^E=R^N$, (III) at $u$ is (IV) at $v_j=0$, $\zeta_j=0$, which is feasible and costs nothing. (iii) Raising $\kappa$ relaxes (I) and (III) and leaves (II) and (IV) unchanged.
\end{proof}

Part (ii) is the reason the second stage matters only with emergency ratings.

\subsection{Exact Solution}

The program has a constraint per $(m,j,\sigma)$ in each of (III) and (IV), about $1.3\times10^5$ per first contingency on IEEE 118, and a second stage per $j$. Most of these are never required. Call a second stage \emph{open} when its variables and at least one of its constraints are in the reduced program. The procedure is:
\begin{enumerate}
\item Start at $u=0$ with no constraints and no open second stage.
\item Find every violated constraint of (II) and (III) over all $(m,j)$, and check (IV) for every $j$ at its current values, which are $v_j=0$, $\zeta_j=0$ for a stage that is not open.
\item Add the most violated constraints of each class and direction. If none is violated except (IV) at stages that are not open, open the few that are violated most.
\item Solve the reduced linear program \cite{huangfu2018} and return to step 2. Stop when nothing is violated or the program is infeasible.
\end{enumerate}

\begin{proposition}[Exactness]\label{prop:scopf}
Suppose $p_g+u$ is within unit limits. If the procedure stops with no violated constraint, its solution, with every stage that is not open set to zero, is optimal for \eqref{eq:scopf}. If the reduced program is infeasible, so is \eqref{eq:scopf}.
\end{proposition}
\begin{proof}
Let $z$ be the optimal value of \eqref{eq:scopf} and $z_r$ that of the reduced program.
\begin{enumerate}
\item \emph{$z\le z_r$.} The final solution, extended by zeros, satisfies every constraint of \eqref{eq:scopf}: all of them were checked, and the zero second stage is within its limits because $p_g+u$ is. The zeros add no cost.
\item \emph{$z_r\le z$.} Take any feasible point of \eqref{eq:scopf} and drop the stages that are not open. What remains satisfies the reduced program, which has only some of the constraints, and costs no more, because the dropped terms are nonnegative.
\end{enumerate}
The two values are equal. Step 2 also shows that an infeasible reduced program leaves \eqref{eq:scopf} with no feasible point.
\end{proof}

Each first contingency receives one of five outcomes: secure with no action; secure with redispatch; secure with load loss, which P6 permits; insecure, when \eqref{eq:scopf} has no feasible point; or an N-1 violation, when (I) fails.

If the scaled base dispatch lies outside unit limits, the first stage must restore them, because the condition of Proposition~\ref{prop:scopf} fails otherwise. On IEEE 39 at 110\% load, 6 units start above $p^{\max}$, and without this step 18 of 35 first contingencies come out cheaper than in the full program. The number of stages opened at once also matters. A first contingency whose flow just after $k$ exceeds $R^N$ violates (IV) in almost every post-$j$ state at $u=0$, and opening all of those stages is exact but slow. For example, one case on ACTIVSg2000 opens 2{,}749 stages, with 5.2 million columns, and takes 276~s. Opening a few stages, and only when no other constraint is violated, changes nothing in the proof and solves that case in 1.4~s.

\subsection{Breaker-Defined Events}

Breaker-defined events (a bus or breaker fault, P2, or a stuck breaker, P4) remove several branches and may trip units \cite{nerc_tpl001}. Contingencies are also often analyzed with respect to the breaker configuration, and multiple modeled branch elements may be removed to isolate a single fault (P1). To consider these types of events, the DC network is refactored without its branches, and second contingencies use the LODFs of that network. Redispatch for a lost unit is fixed at zero. Islanded load and generation are picked up by the slack or, optionally, by the remaining units in proportion to their capacity. If an event islands the slack, the largest remaining unit becomes the reference. Events that island a bus are reported as such.

%======================================================================
\section{Case Studies}\label{sec:cases}
%======================================================================

\subsection{Setup}

The systems are IEEE 118, ACTIVSg200 and ACTIVSg2000 \cite{birchfield2017}, and PEGASE 1354 and 2869 \cite{fliscounakis2013,josz2016}, from MATPOWER and pandapower \cite{zimmerman2011,thurner2018}. IEEE 30, 39 and 57 are used to compare the corrective program with the fully written-out one. As in \cite{thacker2026}, $\E$ consists of the non-bridge branches, islanding pairs are screened by a graph test, and thermal ratings are calibrated on N-1 flows with a margin of 1.25, the factor of \cite{kaplunovich2016}. Unless stated, the load factor is 1.0 and ramps are 10\% of capacity.

\subsection{Elements That Are Not Branches}

\begin{figure}[t]
\centering
\includegraphics[width=\columnwidth]{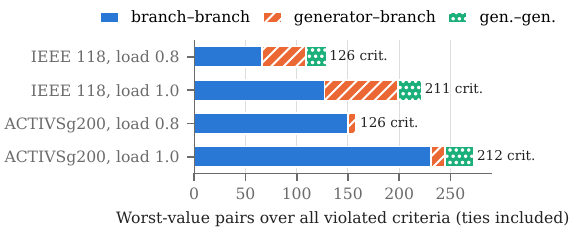}
\caption{Pairs that attain the worst value of some violated criterion (ties included), by family, in the mixed search; the label gives the number of violated criteria.}
\label{fig:families}
\end{figure}

Table~\ref{tab:mixed} compares the mixed search with brute force over all branch--branch, generator--branch and generator--generator pairs. Each criterion's brute force is independent, so on PEGASE a random sample of criteria is an exact check of the criteria it covers. The identities of Lemma~\ref{lem:shift}, Theorem~\ref{thm:budget} and Lemma~\ref{lem:gg} hold to $2\times10^{-13}$ relative on every system. On IEEE 118, including generators raises the violated criteria from 155 to 211, and pairs with a generator make up 95 of the 222 tied maximizers (Fig.~\ref{fig:families}). On ACTIVSg200 they make up 42 of 273 at 100\% loading and 9 of 159 at 80\%.

\begin{table}[t]
\caption{Mixed Branch and Generator Search Against Brute Force}\label{tab:mixed}
\centering
\footnotesize
\begin{tabular}{@{}lrrrr@{}}
\toprule
System & Criteria & Violated & Mismatch & Fewer evals\\
\midrule
IEEE 118 & all & 211 & 0 & 230$\times$\\
ACTIVSg200 & all & 212 & 0 & 156$\times$\\
PEGASE 1354 & 80 sampled & 52 & 0 & 1{,}802$\times$\\
PEGASE 2869 & 40 sampled & 30 & 0 & 4{,}271$\times$\\
\bottomrule
\end{tabular}
\end{table}

\subsection{Adjustment}

Table~\ref{tab:adjust} compares the bound-based separation with full enumeration at 90\% loading. Status, redispatch and witness agree for every first contingency checked. The bound $|d^{(k)}_{mj}|\le\xi^{(k)}_m/(b_jQ^{(k)}_{jj})^{1/2}$ behind Proposition~\ref{prop:immune} held with worst ratio exactly one. On PEGASE 1354 the search needs a third as many evaluations but runs nine times slower than vectorized enumeration (110~s against 12~s) due to its interpreted scan.

\begin{figure}[t]
\centering
\includegraphics[width=\columnwidth]{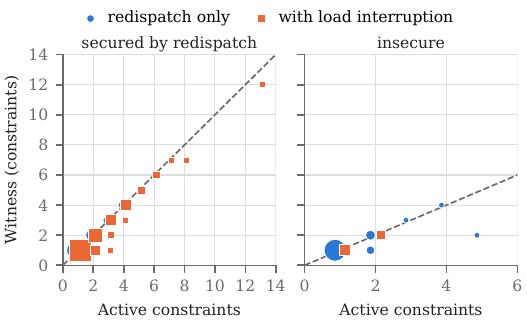}
\caption{Witness (constraints with a nonzero dual) against the active constraints counted by Theorem~\ref{thm:basis}, at load 0.9 on IEEE 118, ACTIVSg200 and 40 sampled first contingencies of PEGASE 1354. Marker area grows with the number of first contingencies at a point.}
\label{fig:witness}
\end{figure}

The count of Theorem~\ref{thm:basis} was checked at the vertex of 512 first contingencies that are secured by redispatch or insecure, with and without load interruption, and held in every one (Fig.~\ref{fig:witness}). The vertex was nondegenerate in 469 of the contingencies, and in 480 the constraints with a nonzero dual are all of the active constraints. Witnesses stay small because few variables are strictly inside their bounds at the optimum, not because $d$ is small. On the two smaller systems $d$ is 37 to 152, and is at least 259 on PEGASE 1354.

\begin{table}[t]
\caption{Bound-Based Separation Against Enumeration (Witness: Largest Size)}\label{tab:adjust}
\centering
\footnotesize
\begin{tabular}{@{}lrrrr@{}}
\toprule
System & First cont. & Agree & Fewer evals & Witness\\
\midrule
IEEE 118 & 177 & 177 & 12$\times$ & 4\\
IEEE 118, load shed & 177 & 177 & 9$\times$ & 7\\
ACTIVSg200 & 173 & 173 & 25$\times$ & 4\\
PEGASE 1354 & 40 sampled & 40 & 3$\times$ & 4\\
PEGASE 1354, load shed & 40 sampled & 40 & 3$\times$ & 12\\
\bottomrule
\end{tabular}
\end{table}

\subsection{Corrective Redispatch}

\begin{figure}[t]
\centering
\includegraphics[width=\columnwidth]{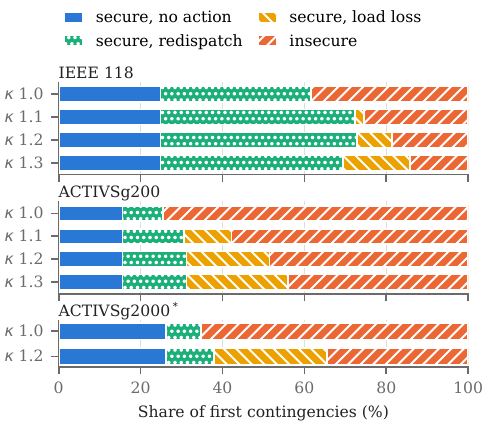}
\caption{Outcomes of the corrective program against the emergency factor $\kappa$, as a share of first contingencies. $^*$Every fifth first contingency of ACTIVSg2000 (552).}
\label{fig:kappa}
\end{figure}

The settings are a second-stage ramp of 10\%, $\omega=10^{-3}$ and $\mu=1000$. With $\kappa=1$ and no second stage, the program reproduced the statuses and costs of Section~\ref{sec:adjust} on all 177 first contingencies of IEEE 118 at 80\% and 100\% loading. Row and column generation matched the fully written-out program on IEEE 30, 39 and 57 at six load and $\kappa$ settings, with largest residual $1.2\times10^{-14}$. Table~\ref{tab:scopf} gives the outcomes, and Fig.~\ref{fig:kappa} adds $\kappa=1.1$ and 1.3.

\begin{table}[t]
\caption{The P6 Sequence in DC: Outcomes per First Contingency}\label{tab:scopf}
\centering
\footnotesize
\setlength{\tabcolsep}{4pt}
\begin{tabular}{@{}lrrrrrr@{}}
\toprule
System & $\kappa$ & Insec. & No action & Redisp. & Load loss & Time\\
\midrule
IEEE 118 & 1.0 & 68 & 44 & 65 & 0 & 5\,s\\
(177) & 1.2 & 33 & 44 & 85 & 15 & 4\,s\\
ACTIVSg200 & 1.0 & 129 & 27 & 17 & 0 & 20\,s\\
(173) & 1.2 & 84 & 27 & 27 & 35 & 46\,s\\
ACTIVSg2000 & 1.0 & 360 & 145 & 47 & 0 & 0.45\,s\\
(552) & 1.2 & 190 & 145 & 64 & 153 & 1.8\,s\\
\bottomrule
\multicolumn{7}{@{}p{8.2cm}@{}}{\scriptsize Time: whole system on IEEE 118 and ACTIVSg200; per first contingency on ACTIVSg2000, where every fifth first contingency is run. Largest residual $4.1\times10^{-13}$.}
\end{tabular}
\end{table}

\begin{figure}[t]
\centering
\includegraphics[width=\columnwidth]{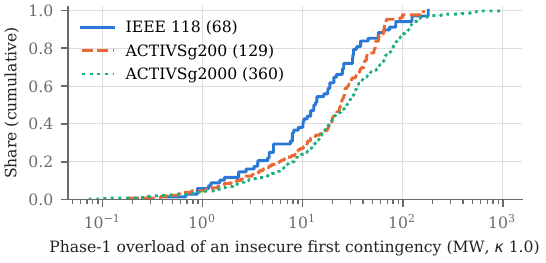}
\caption{Phase-1 overload of each insecure first contingency at $\kappa=1$, as a cumulative share: the smallest uniform relaxation of the constraints in the reduced program that makes it feasible, which is a lower bound on the relaxation the full program needs. The count is in parentheses.}
\label{fig:overload}
\end{figure}

Emergency ratings with the second action cut the insecure count by 51\% on IEEE 118 and 35\% on ACTIVSg200 at $\kappa=1.2$, so the single-rating reading overstates insecurity. On IEEE 118 redispatch does most of the work, while on ACTIVSg200 the redispatch-only count barely moves past $\kappa=1.1$ and load loss secures the rest. Most insecure first contingencies are far from feasible (Fig.~\ref{fig:overload}): at $\kappa=1$ the phase-1 overload has median 13~MW on IEEE 118, 24~MW on ACTIVSg200 and 28~MW on ACTIVSg2000. The ratings are calibrated on N-1 flows only and the ramp is 10\%, so large N-1-1 overloads are expected.

\subsection{Breaker-Defined Events}

\begin{figure*}[t]
\centering
\includegraphics[width=\textwidth]{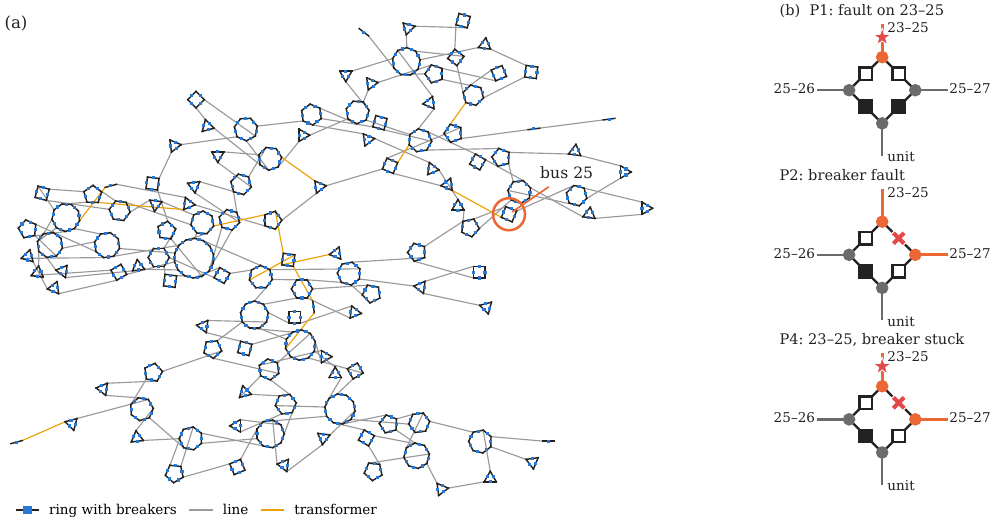}
\caption{The synthetic breaker layout of IEEE 118. (a) The whole system: each bus is a ring whose size grows with the number of positions, and lines join the rings. The placement is schematic. (b) The ring at bus 25 and three events there: a fault on line 23--25 (P1), an internal fault of the breaker between lines 23--25 and 25--27 (P2), and a fault on line 23--25 with that breaker stuck (P4). Open squares are breakers that open, the cross is the faulted or stuck breaker, the star is the fault, and the positions in orange are lost. The unit is the generator at bus 25 and 25--26 is a transformer.}
\label{fig:rings}
\end{figure*}

Every bus of IEEE 118 was given a synthetic breaker ring with one position per connected branch, generator, load and shunt (Fig.~\ref{fig:rings}). The result has 539 nodes and 532 breakers. A topology processor then generated every P1, P2 and P4 event: a fault opens the breakers on either side of the faulted position, a breaker fault (P2) clears the positions on both sides of the breaker, and a stuck breaker (P4) extends a P1 fault to the position behind it. In a ring, a P2 and a P4 event often remove the same two elements. Table~\ref{tab:events} reports the run of each event through the corrective program at $\kappa=1.2$ as a single event without a second contingency. With ratings calibrated on branch outages alone, 9 P1 events exceed emergency ratings. With ratings calibrated on branches and generators, every P1 event is secure without action. Even then, 78 of the P4 events require redispatch, exceed emergency ratings, or cannot be restored. Single-element N-1 analysis does not identify these events.

\begin{table}[t]
\caption{Breaker-Defined Events on IEEE 118 With Breaker Rings ($\kappa=1.2$)}\label{tab:events}
\centering
\footnotesize
\setlength{\tabcolsep}{4pt}
\begin{tabular}{@{}llrrrr@{}}
\toprule
Ratings & Events & No action & Redisp. & Emerg. viol. & Insecure\\
\midrule
Branch N-1 & P1 (253) & 226 & 4 & 9 & 0\\
 & P2 (532) & 452 & 25 & 47 & 2\\
 & P4 (865) & 717 & 48 & 90 & 4\\
All P1 & P1 (253) & 239 & 0 & 0 & 0\\
 & P2 (532) & 487 & 16 & 20 & 3\\
 & P4 (865) & 781 & 32 & 40 & 6\\
\bottomrule
\multicolumn{6}{@{}p{8.2cm}@{}}{\scriptsize 14 P1, 6 P2 and 6 P4 events remove only a shunt, which does not change a DC flow, and have no status. Emerg.\ viol.: the emergency rating is exceeded just after the event. Insecure: no redispatch restores the normal ratings.}
\end{tabular}
\end{table}

%======================================================================
\section{Discussion and Limitations}\label{sec:discussion}
%======================================================================

The three extensions keep two properties of \cite{thacker2026}: every exclusion is proved within the model, and every reported optimum carries a proof that can be checked. They also keep its limits. The models are linear, and the results are exact for those models. They do not bound the error against the AC equations. The separation of Section~\ref{sec:adjust} needs a vectorized scan before it beats enumeration in wall time on large systems. Voltage constraints under adjustment, and the loss of a generator's voltage control, which adds a free coordinate to the voltage model instead of removing a term, are not considered. In the corrective program the outcomes depend on the ratings rule: calibrating on every P1 element raised a few ratings by up to 4.2 times. The ring layouts are synthetic; another arrangement would yield different events, and load connected to a cleared position remains at its bus.

%======================================================================
\section{Conclusion}\label{sec:conclusion}
%======================================================================

Splitting a linear network model into a part that changes by low-rank terms and a bus-local part extends the minimum bounding sets of \cite{thacker2026} beyond branches and beyond a single action. Injection elements fit through a shift-then-remove formula, and their coupling to branches is limited by a cut-space budget. Adjustment separates by a single-outage search after the first contingency, and every first contingency comes with a witness whose size follows from the vertex. The full P6 sequence, with emergency ratings, a second corrective action and load loss, is a two-stage program that row and column generation solves. Second stages are created only when required by a constraint. On public systems of up to 2{,}869 buses every comparison with brute force or the written-out program agreed, and emergency ratings with the second action removed a third to a half of the insecure first contingencies.

\bibliographystyle{IEEEtran}
\bibliography{references}

@misc{thacker2026,
  author = {T. N. Thacker},
  title  = {Minimum bounding sets for {N-1-1} branch contingencies under thermal and voltage limits in linear network models},
  note   = {arXiv:2610.12606, submitted for publication},
  year   = {2026}
}

@misc{nerc_tpl001,
  author = {{North American Electric Reliability Corporation}},
  title  = {{TPL-001-5.1} -- Transmission System Planning Performance Requirements},
  note   = {Effective Jul. 1, 2023},
  year   = {2020}
}

@misc{turitsyn2012,
  author = {K. S. Turitsyn and P. A. Kaplunovich},
  title  = {Fast algorithm for {N-2} contingency problem},
  note   = {arXiv:1211.0728},
  year   = {2012}
}

@article{kaplunovich2016,
  author  = {P. Kaplunovich and K. Turitsyn},
  title   = {Fast and reliable screening of {N-2} contingencies},
  journal = {IEEE Trans. Power Syst.},
  year    = {2016},
  volume  = {31},
  number  = {6},
  pages   = {4243--4252},
  note    = {doi: 10.1109/TPWRS.2015.2510586}
}

@inproceedings{kaplunovich2013,
  author    = {P. A. Kaplunovich and K. S. Turitsyn},
  title     = {Fast selection of {N-2} contingencies for online security assessment},
  booktitle = {Proc. IEEE PES General Meeting},
  year      = {2013},
  pages     = {1--5},
  note      = {doi: 10.1109/PESMG.2013.6672792}
}

@article{guler2007,
  author  = {T. G{\"u}ler and G. Gross and M. Liu},
  title   = {Generalized line outage distribution factors},
  journal = {IEEE Trans. Power Syst.},
  year    = {2007},
  volume  = {22},
  number  = {2},
  pages   = {879--881}
}

@article{ronellenfitsch2017,
  author  = {H. Ronellenfitsch and D. Manik and J. H{\"o}rsch and T. Brown and D. Witthaut},
  title   = {Dual theory of transmission line outages},
  journal = {IEEE Trans. Power Syst.},
  year    = {2017},
  volume  = {32},
  number  = {5},
  pages   = {4060--4068},
  note    = {doi: 10.1109/TPWRS.2017.2658022}
}

@article{kaiser2020,
  author  = {F. Kaiser and J. Strake and D. Witthaut},
  title   = {Collective effects of link failures in linear flow networks},
  journal = {New J. Phys.},
  year    = {2020},
  volume  = {22},
  number  = {1},
  pages   = {013053},
  note    = {doi: 10.1088/1367-2630/ab6793}
}

@article{guo2020,
  author  = {L. Guo and C. Liang and A. Zocca and S. H. Low and A. Wierman},
  title   = {Line failure localization of power networks {Part I}: Non-cut outages},
  journal = {IEEE Trans. Power Syst.},
  year    = {2021},
  volume  = {36},
  number  = {5},
  pages   = {4140--4151},
  note    = {doi: 10.1109/TPWRS.2021.3066336}
}

@inproceedings{fan2012,
  author    = {N. Fan and R. Chen and J.-P. Watson},
  title     = {{N-1-1} contingency-constrained optimal power flow by interdiction methods},
  booktitle = {Proc. IEEE PES General Meeting},
  year      = {2012},
  pages     = {1--6},
  note      = {doi: 10.1109/PESGM.2012.6345713}
}

@article{abdikhorsand2017,
  author  = {M. Abdi-Khorsand and M. Sahraei-Ardakani and Y. M. Al-Abdullah},
  title   = {Corrective transmission switching for {N-1-1} contingency analysis},
  journal = {IEEE Trans. Power Syst.},
  year    = {2017},
  volume  = {32},
  number  = {2},
  pages   = {1606--1615}
}

@article{monticelli1987,
  author  = {A. Monticelli and M. V. F. Pereira and S. Granville},
  title   = {Security-constrained optimal power flow with post-contingency corrective rescheduling},
  journal = {IEEE Trans. Power Syst.},
  year    = {1987},
  volume  = {2},
  number  = {1},
  pages   = {175--180}
}

@article{capitanescu2011,
  author  = {F. Capitanescu and J. L. Martinez Ramos and P. Panciatici and D. Kirschen and A. Marano Marcolini and L. Platbrood and L. Wehenkel},
  title   = {State-of-the-art, challenges, and future trends in security constrained optimal power flow},
  journal = {Electr. Power Syst. Res.},
  year    = {2011},
  volume  = {81},
  number  = {8},
  pages   = {1731--1741}
}

@article{capitanescu2007,
  author  = {F. Capitanescu and L. Wehenkel},
  title   = {Improving the statement of the corrective security-constrained optimal power-flow problem},
  journal = {IEEE Trans. Power Syst.},
  year    = {2007},
  volume  = {22},
  number  = {2},
  pages   = {887--889}
}

@article{ardakani2013,
  author  = {A. J. Ardakani and F. Bouffard},
  title   = {Identification of umbrella constraints in {DC}-based security-constrained optimal power flow},
  journal = {IEEE Trans. Power Syst.},
  year    = {2013},
  volume  = {28},
  number  = {4},
  pages   = {3924--3934}
}

@article{zeng2013,
  author  = {B. Zeng and L. Zhao},
  title   = {Solving two-stage robust optimization problems using a column-and-constraint generation method},
  journal = {Oper. Res. Lett.},
  year    = {2013},
  volume  = {41},
  number  = {5},
  pages   = {457--461}
}

@misc{tara,
  author       = {{PowerGEM}},
  title        = {{TARA} software},
  howpublished = {[Online]. Available: \url{https://power-gem.co/software/tara-software/}},
  note         = {Accessed: Dec. 3, 2026}
}

@article{mcconnell2011,
  author  = {R. M. McConnell and K. Mehlhorn and S. N{\"a}her and P. Schweitzer},
  title   = {Certifying algorithms},
  journal = {Comput. Sci. Rev.},
  year    = {2011},
  volume  = {5},
  number  = {2},
  pages   = {119--161}
}

@book{chinneck2008,
  author    = {J. W. Chinneck},
  title     = {Feasibility and Infeasibility in Optimization: Algorithms and Computational Methods},
  publisher = {Springer},
  address   = {New York},
  year      = {2008}
}

@article{huangfu2018,
  author  = {Huangfu, Qi and Hall, J. A. Julian},
  title   = {Parallelizing the dual revised simplex method},
  journal = {Mathematical Programming Computation},
  volume  = {10},
  number  = {1},
  pages   = {119--142},
  year    = {2018}
}

@article{birchfield2017,
  author  = {A. B. Birchfield and T. Xu and K. M. Gegner and K. S. Shetye and T. J. Overbye},
  title   = {Grid structural characteristics as validation criteria for synthetic networks},
  journal = {IEEE Trans. Power Syst.},
  year    = {2017},
  volume  = {32},
  number  = {4},
  pages   = {3258--3265}
}

@article{fliscounakis2013,
  author  = {S. Fliscounakis and P. Panciatici and F. Capitanescu and L. Wehenkel},
  title   = {Contingency ranking with respect to overloads in very large power systems taking into account uncertainty, preventive, and corrective actions},
  journal = {IEEE Trans. Power Syst.},
  year    = {2013},
  volume  = {28},
  number  = {4},
  pages   = {4909--4917}
}

@misc{josz2016,
  author = {C. Josz and S. Fliscounakis and J. Maeght and P. Panciatici},
  title  = {{AC} power flow data in {MATPOWER} and {QCQP} format: {iTesla}, {RTE} snapshots, and {PEGASE}},
  note   = {arXiv:1603.01533},
  year   = {2016}
}

@article{zimmerman2011,
  author  = {R. D. Zimmerman and C. E. Murillo-S{\'a}nchez and R. J. Thomas},
  title   = {{MATPOWER}: Steady-state operations, planning, and analysis tools for power systems research and education},
  journal = {IEEE Trans. Power Syst.},
  year    = {2011},
  volume  = {26},
  number  = {1},
  pages   = {12--19}
}

@article{thurner2018,
  author  = {L. Thurner and A. Scheidler and F. Sch{\"a}fer and J.-H. Menke and J. Dollichon and F. Meier and S. Meinecke and M. Braun},
  title   = {pandapower---An open-source {P}ython tool for convenient modeling, analysis, and optimization of electric power systems},
  journal = {IEEE Trans. Power Syst.},
  year    = {2018},
  volume  = {33},
  number  = {6},
  pages   = {6510--6521},
  note    = {doi: 10.1109/TPWRS.2018.2829021}
}

\end{document}